\documentclass[letterpaper,10pt,twocolumn]{article}
\usepackage[letterpaper,margin=.75in,columnsep=.25in]{geometry}
\usepackage[T1]{fontenc}
\usepackage{mathptmx}
\usepackage{tgtermes}
\usepackage{setspace}
\usepackage{amsmath,amssymb,mathtools}
\usepackage{booktabs}
\usepackage{array}
\usepackage{tabularx}
\usepackage{graphicx}
\usepackage{xcolor}
\usepackage{microtype}
\usepackage{xurl}
\usepackage{cite}

\usepackage[hidelinks]{hyperref}
\usepackage{enumitem}
\usepackage{tikz}
\usetikzlibrary{arrows.meta,positioning,fit,calc}

\usepackage{pgfplots}
\pgfplotsset{compat=1.18}
\usepackage{placeins}
\usepackage[font=small,labelfont=bf]{caption}
\title{Heterogeneous Cognitive Processing:\\A Systems Perspective on Agentic Workloads}
\author{\begin{tabular}{c}
Thanh Hoang Le Hai\textsuperscript{1,2,3}, Huy Nguyen Tuan\textsuperscript{2,3}, Nhan Nguyen Phuc\textsuperscript{2,3},\\
Duong Nguyen Anh\textsuperscript{2,3}, Thu Ho Thi Minh\textsuperscript{2,3}, and Nam Thoai\textsuperscript{1,2}\\[.5em]
\small \textsuperscript{1}High Performance Computing Laboratory\\
\small \textsuperscript{2}Faculty of Computer Science and Engineering\\
\small Ho Chi Minh City University of Technology (HCMUT), VNU-HCM\\
\small \textsuperscript{3}Agentivium AI\\[.4em]
\small \{thanhhoang,huy.nguyentuank22,nhan.nguyen2005phuyen,\\
\small duong.nguyen14112005,thu.hominh1704xx,namthoai\}@hcmut.edu.vn
\end{tabular}}
\date{}
\begin{document}
\maketitle
\begin{abstract}
Agentic systems execute workflows that combine action selection, information assessment, tool interaction, and open-ended generation. Although these operations have different output contracts and computational requirements, they are often implemented through a uniform general-purpose language-model interface. Recent specialized decision processors make alternative execution mechanisms practical and motivate revisiting this assumption through the principles of heterogeneous computing. We present heterogeneous cognitive processing (HCP), a workload-first systems abstraction that distinguishes computational heterogeneity in cognitive operations from model diversity and from the execution policies used to assign operations to processors. We develop a correspondence with processor affinity, state transfer, and coordination in classical heterogeneous systems, and examine the resulting implications at two levels. In matched tool-selection and evidence-relevance tasks, a specialized decision deployment reduces median request latency by 3.40-fold and 2.89-fold relative to a general-purpose model, respectively, while paired quality differences remain unresolved. Within tool selection, available-tool choice and no-tool detection show opposing quality patterns. In an integrated agentic workflow, static specialist execution improves completion and latency with GPT-OSS but produces regressions with two Qwen configurations. The findings identify operation semantics, processor-specific execution profiles, and state-dependent execution boundaries as important dimensions for designing heterogeneous agentic systems.
\end{abstract}

\section{Introduction}
\label{sec:intro}
Large language models have evolved from input-output response generators into engines for multi-step agentic computational workflows. Rather than producing a single response, an agent can interpret an objective, choose an action, invoke a tool, assess its result, and continue processing as the environment changes. Such execution occurs across software engineering, information retrieval, scientific analysis, and autonomous task execution, despite the differences among these application domains~\cite{ref_react,ref_paperqa2,liu2024agentbench}. From a systems perspective, these workloads contain interdependent operations whose processing requirements are not uniform: some select from a bounded set of outcomes, others construct new content, and still others perform verification or update external state.

Many LLM-centered agent implementations organize these operations around general-purpose language models. A unified generative interface is attractive because it allows many functions to share the same model and context, but it also conceals distinctions among computational tasks. Selecting a tool identifier, judging whether evidence supports a claim, synthesizing a tool argument, and generating a final answer may all appear as model calls even though their output spaces, validation criteria, and dependencies differ~\cite{ref_react,schick2023toolformer}. The resulting deployment can be functionally flexible without making the underlying processing requirements explicit. This distinction becomes increasingly important when the boundaries between operations affect the number of invocations and the context passed between them~\cite{ref_agentic_characterization,ref_production_semantics}. Retaining complete execution histories can itself increase the context processed by later routing decisions~\cite{rajib2026gated}.

Prior research already addresses part of this mismatch by routing between large and small language models or cascading models with different quality-cost profiles~\cite{ref_frugalgpt,ref_routellm,ref_agentrouter_2026}. Recent serving work also combines model selection with workflow-level latency and load estimates~\cite{ni2026chimera}. Recent specialized decision processors make a further distinction in computational mechanisms concrete. While general-purpose language models typically produce decisions through a generative decoding interface, decision-oriented engines such as Jev and LiquidAI D1 offer bounded selection and scoring interfaces~\cite{ref_jev,ref_d1}. Their emergence motivates analyzing agentic computation at the level of operation requirements and compatible execution mechanisms. This analysis precedes any particular benchmark outcome: the central issue is how distinct processing regimes interact within a state-dependent workflow. The availability of bounded-choice interfaces makes that issue experimentally accessible without making any particular specialist a defining component of HCP.

Classical heterogeneous computing provides a foundation for examining this question. Its central concern is not simply the coexistence of different processing elements, but the relationship between computational operations and processors with different execution characteristics. Workload decomposition, processor affinity, data transfer, synchronization, and resource constraints jointly determine whether a particular execution mapping is advantageous~\cite{ref_heterogeneous_computing,ref_task_processor_affinity}. Task runtimes such as StarPU and PaRSEC make placement, dependencies, and data movement explicit~\cite{augonnet2011starpu,bosilca2013parsec}. Agentic workloads introduce analogous relationships, although intermediate state is often semantic, operation quality is uncertain, and a decision can change the subsequent control-flow trajectory. These distinctions suggest that the conventional model-centric description of an agent is insufficient for analyzing its computational heterogeneity.

We therefore present \emph{heterogeneous cognitive processing} (HCP) as a workload-first systems abstraction for characterizing cognitive operations and their relationships with computationally distinct execution engines. HCP distinguishes heterogeneity in operation requirements from a heterogeneous execution configuration: the former exists even if all operations use one general-purpose model, while the latter depends on which processors implement compatible operation contracts. This perspective differs from treating heterogeneous capability labels or multiple model endpoints as evidence of distinct processing regimes. It also complements model routing and compound-system optimization, which focus on deciding where to execute requests or modules, by making the computational characteristics and state dependencies of the assigned operations explicit~\cite{ref_routellm,ref_frugalgpt,ref_agentrouter_2026,ref_compound}.

We examine the systems implications of HCP through two complementary empirical studies. The first uses matched bounded decision contracts for tool selection and evidence relevance to characterize quality, latency, and behavioral differences between a general-purpose model and a specialized decision processor. The second uses scientific literature analysis as one representative agentic workflow to study the consequences of static decision offloading across three base language models. The operation-level results reveal substantial latency differences and a quality crossover between available-tool selection and no-tool rejection. The workflow-level results reveal improvements in completion and latency for GPT-OSS alongside regressions for Qwen configurations, illustrating why the gains of a local processor cannot be assumed to carry over to a state-dependent workflow.

The main contributions of this paper are as follows:
\begin{itemize}[leftmargin=1.5em,itemsep=0.3em,topsep=0.4em]
\item \textbf{A heterogeneous-computing abstraction for agentic workloads.} We formulate HCP by adapting computational operations, processor compatibility, affinity, and state-transfer concepts to cognitive, state-dependent execution, establishing the distinction between workload heterogeneity and its realization.
\item \textbf{An empirical characterization of cognitive processor affinity.} We compare general-purpose and specialized processing on matched bounded operations, identifying distinct quality-latency profiles and differing behavior within the tool-selection family.
\item \textbf{A systems analysis and research agenda for heterogeneous agentic execution.} We examine contrasting integrated workflow outcomes and derive research directions in semantic affinity, context transfer, operation decomposition, adaptive scheduling, and performance portability.
\end{itemize}

The rest of this paper is organized as follows. Section~\ref{sec:motivation} analyzes the computational gap in agentic workloads, and Section~\ref{sec:hcp} develops the HCP abstraction and its systems implications. Section~\ref{sec:method} integrates methodology, results, and interpretation for the operation-level and workflow-level studies in Sections~\ref{sec:affinity} and~\ref{sec:workflow}. Section~\ref{sec:discussion} discusses the resulting research opportunities for agentic computing. We review related work in Section~\ref{sec:related} and conclude in Section~\ref{sec:conclusion}.

\section{Motivating Heterogeneous Cognitive Processing}
\label{sec:motivation}
We motivate HCP through operation patterns recurring across different agentic domains, rather than defining the abstraction around the scientific-research agent used later in the evaluation.

\subsection{Cognitive diversity across agentic workloads}
A scientific agent selects literature, evaluates evidence and synthesizes findings~\cite{ref_paperqa2}. A coding agent chooses files and tests, generates patches and interprets failures~\cite{choi2026agentsunequal}. A browser agent selects interface actions, extracts structured information and fills forms~\cite{liu2024agentbench,ref_osworld_human_2026}. An autonomous computing agent evaluates resource states, selects experiments, generates job scripts and interprets results. These workloads differ in purpose but interleave bounded decisions, semantic assessment, open-ended generation, and deterministic execution. Such operations can be conceptually distinct even when implemented together by the same LLM. Toolformer provides an example of integrating API selection, argument construction, and result use into language modeling~\cite{schick2023toolformer}. Workload measurements also show task-dependent latency and resource bottlenecks, including different resource dynamics for uses of the same tool~\cite{ref_agentsysbench,choi2026agentsunequal}.

\begin{figure*}[t]
\centering
\includegraphics[width=\textwidth]{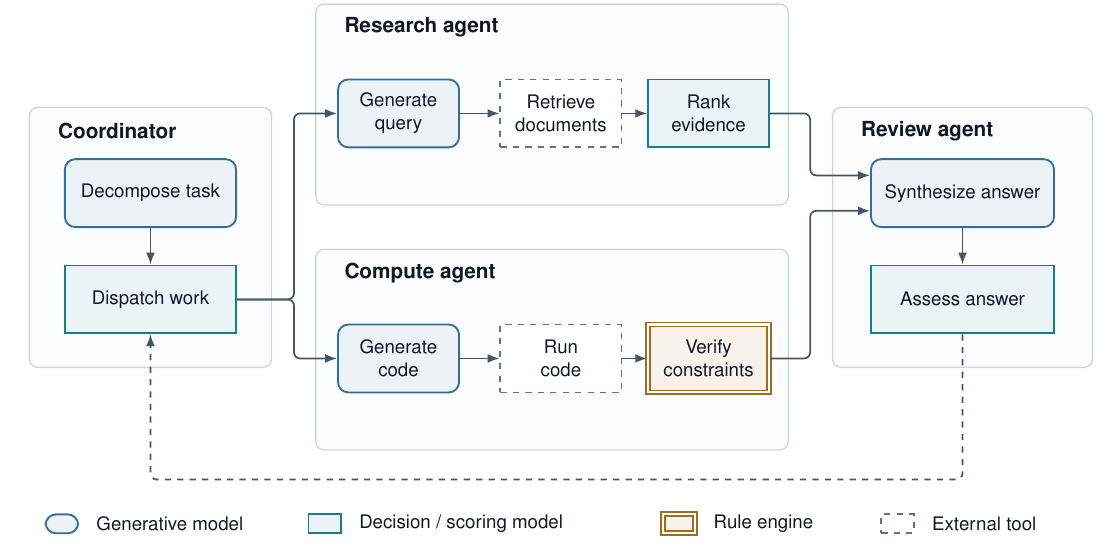}
\caption{An illustrative multi-agent operation graph. Agent boundaries group operations; node colors and border styles identify a possible processor assignment, with external tools shown separately. Solid edges denote dependencies; the dashed edge returns review feedback.}
\label{fig:operations}
\end{figure*}

Figure~\ref{fig:operations} illustrates one possible processor assignment in a multi-agent workflow: an agent can use several processing mechanisms, while the same mechanism can serve operations in different agents.

An agentic workflow combines operations that differ in their input dependencies, output spaces, and validation conditions. Action selection determines which of several admissible transitions to execute; argument construction synthesizes a context-dependent artifact; evidence assessment estimates a semantic relation; and verification checks an output against an explicit criterion. These operations can be mediated by the same language model and returned through a common interface, yet the interface does not determine the computational structure of the work. In particular, a choice among finite alternatives and an unconstrained generation request need not admit the same efficient implementation, and a nominally short response may still depend on extensive contextual reasoning.

Classical heterogeneous computing likewise separates an application's logical functions from the processing elements that implement them. The existence of several functions does not by itself require several processors; heterogeneous computing becomes consequential when their computational demands and the available processing mechanisms yield different suitability and cost profiles. Agentic workloads add semantic dependencies that may span several model invocations, tools, and stored intermediate artifacts. Consequently, characterizing an agent by model count, token count, or agent role alone misses the relationships needed to understand execution alternatives.

\begin{figure*}[t]
\centering
\includegraphics[width=\textwidth]{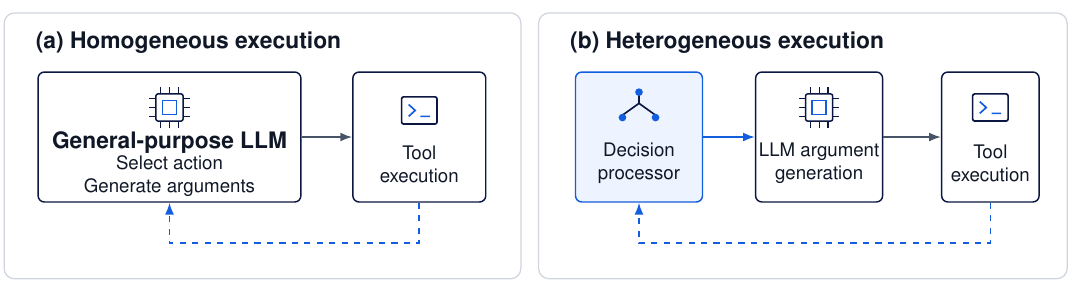}
\caption{Two execution realizations of action selection and argument construction: (a) a shared LLM call and (b) separate decision and generation stages. Solid arrows denote execution dependencies; dashed arrows return state or evidence for subsequent decisions.}
\label{fig:classical}
\end{figure*}

Figure~\ref{fig:classical} contrasts a homogeneous path that combines action selection and argument generation with a heterogeneous path that separates the two functions. Decomposition can expose a faster bounded decision but also introduce state transfer, an additional LLM invocation, and different downstream actions.

\subsection{Specialization and execution boundaries}
Recent decision-oriented processors make the computational distinction practically observable. General-purpose LLMs can implement bounded choice by generating a serialized answer, whereas specialized engines expose typed selection or scoring interfaces that need not follow the same token-generation path. Jev and D1 exemplify this emerging design space~\cite{ref_jev,ref_d1}, alongside other predictive, symbolic, and deterministic components. REFLEX and S1-MAS already explore decision offloading and computational division of labor in agents~\cite{ref_reflex,ref_s1mas}. The architectural question is not whether a specialist is categorically better than an LLM, but what operation semantics make two implementations compatible and how their quality, latency, context requirements, and failure behavior compare.

The resulting research problem has two layers. At the operation level, one must determine which processing requirements distinguish meaningful computational regimes and measure how candidate processors satisfy those requirements. At the workflow level, assigning a function to another engine creates an execution boundary: context must be transferred, dependencies preserved, and subsequent work may change because decisions influence future actions. Dyserve illustrates related composition effects by jointly planning model, verification, and backend choices~\cite{qian2026dyserve}. These layers motivate an explicit workload-first model, developed next, before any particular experimental application is introduced.

\subsection{Why local specialization is a systems question}
Three concerns follow from the examples above. Processor suitability can change with the semantics and quality requirements of an operation, even within a single decision category. Decomposition adds context preparation, serialization and coordination overhead. Agent workload and production-trace studies establish the importance of persistent context and serving affinity~\cite{ref_agentic_characterization,ref_production_semantics}; Gated-Memory Routing addresses the related cost of conditioning decisions on accumulated execution history~\cite{rajib2026gated}. Most importantly, agentic decisions change which operations occur next: choosing a tool, requesting evidence or terminating a run changes the remaining trajectory. These effects motivate treating operation requirements, processor affinity and execution realization as separate but connected systems concerns.

\section{Heterogeneous Cognitive Processing}
\label{sec:hcp}
\subsection{Agentic workloads and cognitive operations}
We represent an agentic workload as $\mathcal{W}=(\mathcal{O},\mathcal{S},\mathcal{T})$, where $\mathcal{O}$ is the set of possible operations, $\mathcal{S}$ the execution states, and $\mathcal{T}$ a state-transition relation conditioned on operation outputs. This representation describes possible logical work without prescribing a fixed sequence of model invocations.

Classical heterogeneous computing rests on a relationship among a workload, its computational tasks, and a set of processing elements. Different processors may implement a task with different execution time, resource occupancy, or energy use; the effective mapping depends on compatibility, dependencies, and the movement of intermediate data. The abstraction is therefore relational: heterogeneity is not established by naming several devices, but by characterizing differences in how computational work can be realized. Transferring this principle to agentic computing requires identifying its counterpart to a task or kernel before choosing a particular model or serving backend~\cite{ref_heterogeneous_computing,ref_task_processor_affinity}. StarPU and PaRSEC provide concrete runtime examples of mapping tasks to heterogeneous resources~\cite{augonnet2011starpu,bosilca2013parsec}. Logical workflow requirements and physical execution alternatives are also distinguished in recent heterogeneous-GPU orchestration~\cite{wang2026latencyheterogeneous}.

We call this unit a \emph{cognitive operation}: a semantically meaningful transformation of available information or state into a decision, generated artifact, or updated representation used by subsequent execution. An operation is characterized by its purpose, required input state, dependencies, output contract, validation obligations, and effect on control flow. A compact descriptor is
\begin{equation}
r(o)=\bigl(p(o),d(o),k(o),v(o),e(o)\bigr),
\label{eq:contract}
\end{equation}
where $p$ denotes purpose, $d$ state and evidence dependencies, $k$ the output contract, $v$ verification requirements, and $e$ possible execution effects. These are characteristics of the logical work, not of whichever model happens to perform it. An operation can retain the same contract when realized through different processors even though their internal computations differ.

\subsection{Cognitive-processing heterogeneity}
The first distinction is between \emph{bounded decision} and \emph{generative construction}. Bounded decisions map a contextual state to a finite set of actions, labels, rankings, or scores with an explicit evaluation rule. Generative construction produces content whose admissible output space and semantic dependencies may be much larger, including action arguments, programs, plans, and synthesized answers. These regimes do not form an exhaustive binary taxonomy: a mixed operation can choose an action while generating its arguments, and semantic assessment can contain both discriminative and generative components. Deterministic checks and external tool execution also contribute to the workflow without necessarily constituting learned cognitive processing. Keeping mixed functions explicit is important because splitting them changes an execution boundary.

These distinctions are computational, rather than synonyms for agent capabilities or psychological System-1/System-2 labels. A single general-purpose LLM may perform all of them; conversely, two differently named agents may both execute the same generative mechanism. What matters is whether the operations impose distinct processing requirements and whether available engines realize them with materially different characteristics. The emergence of decision-specific processing interfaces is one illustration, not a necessary condition for HCP. A useful taxonomy must also remain open to retrieval-based, symbolic, multimodal, predictive, and other future cognitive-processing mechanisms.

\subsection{Processor compatibility and conditional affinity}
Task runtimes characterize supported implementations and resource-dependent execution costs~\cite{augonnet2011starpu,bosilca2013parsec}. In agent orchestration, DeOrch separates worker-agnostic decomposition from worker matching~\cite{wu2026deorch}, while Chimera uses semantic model routing~\cite{ni2026chimera}. These are related compatibility and assignment questions; the following definitions describe HCP operation contracts and their conditional processing profiles.

Let $\mathcal{O}$ denote the cognitive operations of a workload and $\mathcal{P}$ the available processing engines. An engine is a possible implementation of an operation only if it can satisfy that operation's output and state requirements. We express this basic compatibility as $C(o,m\mid s)\in\{0,1\}$ for operation $o$, engine $m$, and relevant state $s$. Compatibility denotes input-output/interface feasibility, not a guarantee of empirical correctness. Compatibility precedes performance optimization: a fast engine that cannot construct required arguments or preserve necessary information is not a feasible substitute for the operation as defined. The relation can be many-to-many, because an LLM may perform bounded and generative functions while a specialized processor may implement several distinct decision contracts.

Among compatible realizations, operation-processor affinity is characterized by a conditional profile
\begin{equation}
\begin{aligned}
\mathbf{A}(o,m\mid s)=\bigl(&Q(o,m\mid s),L(o,m\mid s),
\\ &K(o,m\mid s),R(o,m\mid s)\bigr),
\end{aligned}
\label{eq:affinity}
\end{equation}
where $Q$ denotes operation-specific quality, $L$ processing latency, $K$ execution or monetary cost, and $R$ resource or context requirements. This vector is descriptive; it does not impose a universal scalar ranking, because different workloads impose different quality constraints and preferences. Its state dependence also matters: a processor can perform differently on tool rejection than on selection among available tools, even though both results share a bounded output format.

Operation contracts, compatibility, and conditional processor profiles are distinct from their realization in a complete execution path.

\subsection{Execution realization and dynamic trajectories}
For explicitly defined operations, $\pi(o,s)$ denotes assignment to a compatible processor. The broader execution realization $\rho$ includes operation decomposition, assignment, interface adapters, context preparation, and control policy. A mixed LLM invocation can either remain intact or be decomposed into compatible sub-operations; those alternatives introduce different boundaries even when serving the same high-level function.

A classical task graph often makes data dependencies visible before execution, as in the task-based representation used by PaRSEC~\cite{bosilca2013parsec}. An agentic workflow may instead reveal future work incrementally as intermediate decisions update its semantic state~\cite{ref_agentic_characterization,ref_production_semantics}. We represent a realized execution trajectory as $\tau_\rho=((s_t,o_t,m_t,y_t,s_{t+1}))_{t=1}^{N_\rho}$, where $N_\rho$ is the trajectory length and operation $o_t$ is served by engine $m_t$, produces result $y_t$, and changes state from $s_t$ to $s_{t+1}$. Crucially, replacing the processor of one decision may alter not only its execution time but also the next operation, the number of future operations $N_\rho$, and the evidence encountered. Thus, different execution mappings need not execute identical task graphs.

Assigning adjacent operations to different engines creates a semantic transfer boundary. Its cost can include context selection, serialization, processor-specific encoding, tool-schema adaptation, and generative re-entry to produce arguments after a bounded choice. Related manifestations of runtime- and state-dependent planning appear in heterogeneous-GPU execution graphs, joint model/verifier/backend planning, and selective execution memory~\cite{wang2026latencyheterogeneous,qian2026dyserve,rajib2026gated}. These works study different boundaries and do not directly measure the semantic transfer costs defined here. The resulting performance is an outcome of the full execution realization, not simply a sum of isolated model benchmark latencies. This motivates a distinction between a workload's \emph{potential cognitive heterogeneity}, which is defined by operation requirements, and its \emph{realized heterogeneous execution}, which depends on the selected processors and coordination policy.

\subsection{Implications for systems characterization}
The abstraction motivates two complementary measurements. Matched operation contracts make conditional processor profiles observable independently of complete workflow behavior. Integrated execution studies then reveal how decomposition, coordination, and state-dependent trajectories shape realized outcomes. These measurements connect processor affinity to workflow execution without presupposing an adaptive scheduling mechanism. Section~\ref{sec:method} examines both levels.

\section{Empirical Characterization}
\label{sec:method}
We characterize HCP at two complementary levels. The first study examines conditional processor affinity on bounded operations with matched input-output contracts; the second measures the behavior of integrated homogeneous and heterogeneous agentic workflows. Because the studies use different processors and workloads, they provide distinct evidence for the abstraction rather than a causal chain from local speedups to end-to-end outcomes.

\subsection{Characterizing Operation-Processor Affinity}
\label{sec:affinity}

In the operation-level characterization, we compare a general-purpose small language model and a specialized decision processor on bounded inputs with common semantic output contracts (Table~\ref{tab:processors}). Qwen3-8B-AWQ runs through vLLM 0.8.5 with non-thinking constrained JSON; LiquidAI D1-3B Q8\_0 runs through CUDA llama.cpp with native bounded choices. Both services reside concurrently on an H100 MIG 2g.20gb instance, while measured requests execute sequentially. These configurations implement the same bounded operation contracts through distinct execution mechanisms, enabling direct characterization of their deployed processing profiles.

\begin{table*}[htbp]
\centering\small
\caption{Operation study: shared task semantics and distinct deployments.}
\label{tab:processors}
\begin{tabularx}{\linewidth}{@{}lXX@{}}
\toprule & General-purpose deployment & Decision deployment\\\midrule
Model & Qwen3-8B-AWQ & LiquidAI D1-3B, Q8\_0\\
Runtime & vLLM 0.8.5 & CUDA llama.cpp\\
Output interface & Constrained JSON, non-thinking & Native bounded choice\\
Tool selection & \multicolumn{2}{l}{200 BFCL V3 examples; callable identifier or NO\_TOOL}\\
Relevance & \multicolumn{2}{l}{100 SciFact claims; common frozen BM25 top-10 pool}\\
\bottomrule
\end{tabularx}
\end{table*}

Tool-selection inputs are a frozen stratified BFCL V3 sample~\cite{patil2025bfcl,ref_bfcl_source}; the scorer checks the selected callable or \texttt{NO\_TOOL}, with reference labels withheld from processors. It does not evaluate argument generation or complete BFCL function calling. Evidence-relevance inputs use 100 ID-hashed SciFact test claims and the same ten BM25 candidates per claim from the BEIR corpus~\cite{ref_scifact,ref_beir}. Each processor assigns one of four relevance levels. Ranking effectiveness is evaluated over the shared frozen candidate pool.

Three ordered/counterbalanced timing passes produce 7,200 measured requests: two processors applied to 200 tool inputs and 1,000 claim-document inputs over three passes. Smoke and warmup calls are excluded. The independent sampling units remain 200 BFCL examples and 100 SciFact queries. Reported paired cluster-bootstrap intervals use 10,000 replicates, retaining repeated measurements and candidates within their input cluster~\cite{ref_bootstrap}. Subgroup comparisons are exploratory and unadjusted. Native-protocol request latency includes the deployed service path rather than isolated GPU execution.

\begin{figure*}[t]
\centering
\includegraphics[width=\textwidth]{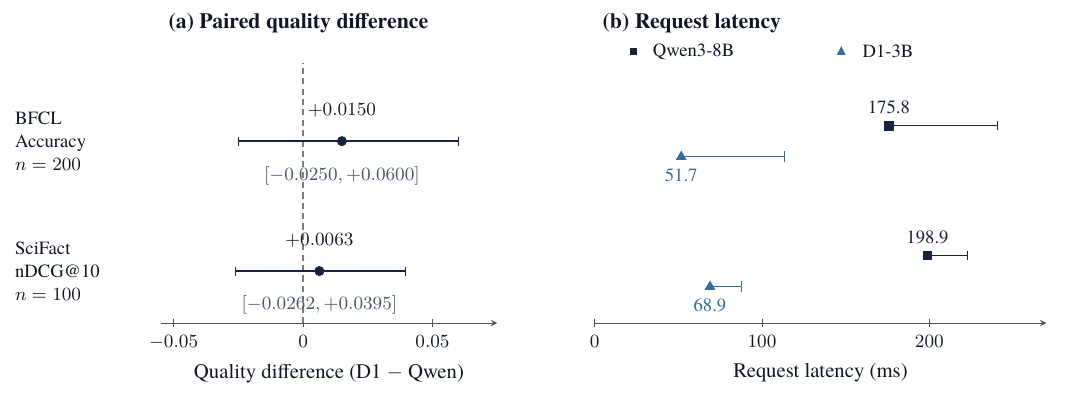}
\caption{Matched-operation quality and latency profiles. (a) Paired D1-Qwen quality differences with 95\% confidence intervals, both crossing zero. (b) Native request medians with whiskers extending to P95; squares denote Qwen3-8B and triangles D1-3B. The ratios of Qwen to D1 median latency are 3.40 for BFCL and 2.89 for SciFact.}
\label{fig:operation}
\end{figure*}

An operation-aware account of cognitive processing should reveal measurable relationships between bounded task requirements and the engines implementing them. We therefore compare two processor configurations on identical decision states rather than infer their suitability from model names or capabilities. Figure~\ref{fig:operation} presents paired quality differences alongside the latency of each native request interface. On BFCL callable selection, Qwen attains accuracy 0.9050 and D1 0.9200; the paired difference is $+0.0150$, with a 95\% interval of $[-0.0250,+0.0600]$. Median request latency is 175.8\,ms for Qwen and 51.7\,ms for D1, a ratio of 3.40. P95 latencies are 240.9 and 113.1\,ms. The deployments therefore differ substantially in latency on these inputs, while the quality interval admits either direction of difference.

\begin{figure*}[t]
\centering
\includegraphics[width=\textwidth]{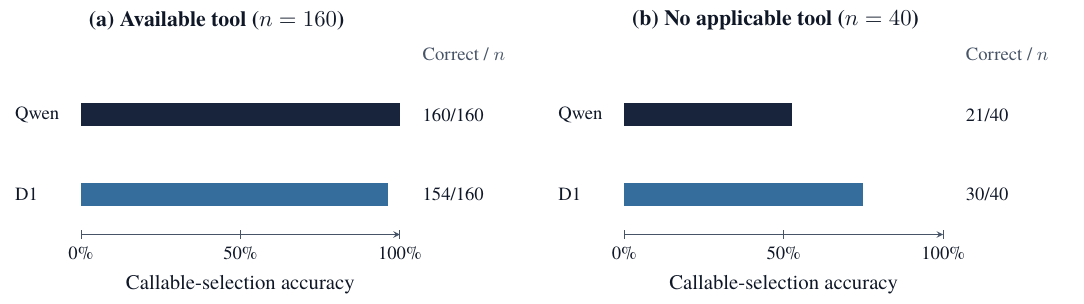}
\caption{Exploratory BFCL affinity crossover. Qwen makes six more correct available-tool selections, while D1 correctly rejects tool use in nine more no-tool cases. Panels share a zero-based accuracy scale; labels report correct decisions over subgroup size.}
\label{fig:crossover}
\end{figure*}

SciFact exhibits a similar latency separation. Restricted-pool nDCG@10 is 0.6591 for Qwen and 0.6654 for D1, compared with 0.6116 for BM25. The paired D1-Qwen difference is $+0.0063$ with interval $[-0.0262,+0.0395]$. Median latency is 198.9 versus 68.9\,ms, a ratio of 2.89; P95 is 222.5 versus 87.7\,ms. These observations identify another bounded contract on which the decision deployment executes faster, with inconclusive comparative quality. They concern the measured quantized services rather than an intrinsic advantage of a model architecture.

The evidence-relevance experiment also illustrates how the apparent quality of a processor depends on the measurement contract and its input coverage. The candidate pool constrains what relevance processing can accomplish. Mean candidate recall is 0.757, and 21 of the 100 claims have no judged relevant candidate. Moreover, 91.1\% of candidates are unjudged. Reranking cannot recover absent documents, and unjudged candidates limit interpretation of ranking quality. The nDCG results therefore describe the common restricted pool rather than retrieval performance over the full SciFact collection. Three invalid Qwen responses, all repeated measurements of one claim-document pair, remain in the evaluation rather than being discarded.

\paragraph{Within-operation variation.}
The pooled BFCL accuracy conceals a more informative distinction between two decisions that share the same bounded output interface. Selecting an appropriate available tool and recognizing that no candidate tool applies pose different semantic requirements; the corresponding correctness counts show a crossover (Figure~\ref{fig:crossover}). When a tool is available, Qwen selects correctly in 160/160 cases and D1 in 154/160. In the 40 no-tool cases, Qwen is correct in 21 and D1 in 30. D1's higher aggregate accuracy combines an advantage in withholding tool use with errors in selecting available tools. The pooled score combines these opposing patterns and obscures the error type that a substitution would introduce. An execution policy sensitive to inappropriate tool use would therefore need a different characterization from one concerned primarily with selecting among valid tools.

The crossover motivates conditioning affinity on the decision situation rather than on output format alone. A single tool-selection profile would hide the trade-off between missed valid actions and inappropriate tool use. Which error matters depends on the surrounding workflow and its validation obligations. The subgroup sizes are small and were examined exploratorily; the finding motivates finer characterization rather than a general dispatch rule. Simple always-first-tool and always-no-tool baselines score 0.580 and 0.200 on this selected subset, further showing why its composition must accompany aggregate accuracy.

\subsection{Heterogeneity in End-to-End Agentic Execution}
\label{sec:workflow}

In the workflow-level study, we examine the original PaperQA2 pilot on 96 common LitQA2 question IDs~\cite{ref_paperqa2} for each of three base models (Table~\ref{tab:workflow-config}). Each question has one homogeneous and one static heterogeneous execution per base model. The homogeneous path uses its base model for decision and generation functions. The heterogeneous path uses Jev for selected tool/action, relevance, and termination decisions, retaining the base model for generation, including arguments when required. Retrieval and other deterministic processing remain tool functions.

\begin{table*}[htbp]
\centering\small
\caption{Workflow study configuration. Pairing is within each base model.}
\label{tab:workflow-config}
\begin{tabularx}{\linewidth}{@{}lX@{}}
\toprule Item & Recorded configuration\\\midrule
Base models & GPT-OSS 120B; Qwen3-235B-A22B-Instruct-2507; qwen3.5-122b-a10b\\
Decision backend & Jev 1.13.0 in the static heterogeneous path\\
Inputs and budget & 96 pilot IDs; prepared corpus; 12-step limit; 600-second timeout\\
Assignment policy & LLM decision/generation versus selected Jev decisions plus LLM generation\\
\bottomrule
\end{tabularx}
\end{table*}

We distinguish successful terminal completion, completion with an extracted reference-matching letter, and raw letter match regardless of terminal status. These pilot metrics are not official LitQA2 grading. Missing or unparsed answers retain their recorded status; matching letters in failed runs do not become valid completed answers. All-attempt wall-clock medians include unsuccessful and truncated runs. Question-paired intervals in the original reports use 20,000 bootstrap resamples; binary GPT-OSS comparisons also report exact McNemar tests~\cite{ref_mcnemar}. Estimated costs are compared only on pairs with complete records in both paths.

The two configurations expose different action interfaces: the original LLM path can emit multiple tool calls, while Jev selects one action and influences the subsequent execution trajectory. We analyze these integrated paths through completion, latency, and tool-use behavior, connecting cognitive-operation decomposition to observable workflow outcomes. The implementation is available in the project repository\footnote{\url{https://github.com/AgentiviumAI/heterogeneous-cognitive-processing}}.

\begin{figure*}[t]
\centering
\includegraphics[width=\textwidth]{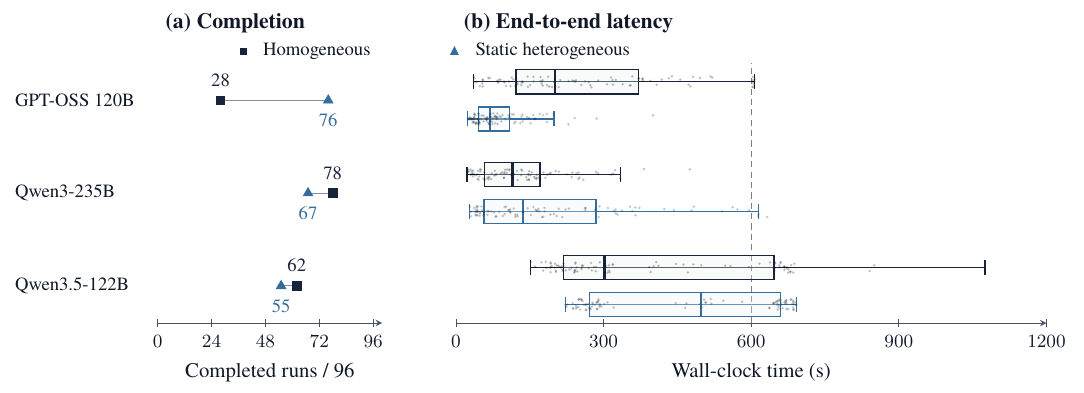}
\caption{Workflow outcomes on 96 paired pilot questions per base model: (a) terminal completion counts and (b) marginal all-attempt latency distributions. Navy denotes homogeneous execution and blue static heterogeneous execution; within each model row, latency boxes follow this order from top to bottom. Boxes span Q1-Q3, center lines mark medians, and whiskers reach the most extreme observations within $1.5\times$IQR of the quartiles. Faint points show all runs, including unsuccessful runs, with vertical-only jitter. The dashed line marks the configured 600-second timeout; longer observed times are retained. The configurations also differ in execution policy.}
\label{fig:outcomes}
\end{figure*}

An operation-level advantage does not necessarily improve an integrated agentic system, because decisions affect subsequent execution and may change the work remaining. This distinction between local acceleration and workflow benefit is central to evaluating HCP in practice. Table~\ref{tab:outcomes} and Figure~\ref{fig:outcomes} show opposite directions across the three PaperQA2 base-model configurations. All comparisons use the same 96 pilot question IDs, paired within each model; they are not independent replications across new question sets.

\begin{table*}[htbp]
\centering\small
\caption{Homogeneous $\rightarrow$ static heterogeneous PaperQA2 outcomes. Completion and completed letter match use all 96 assigned questions as denominator. Median time includes all attempts. Letter matching is a pilot proxy, not official benchmark accuracy.}
\label{tab:outcomes}
\begin{tabularx}{\linewidth}{@{}lXXX@{}}
\toprule Base model & Completed & Completed + letter match & Median time (s)\\\midrule
GPT-OSS 120B & $28\rightarrow76$ & $24\rightarrow74$ & $201.6\rightarrow69.6$\\
Qwen3-235B & $78\rightarrow67$ & $75\rightarrow64$ & $114.8\rightarrow136.8$\\
Qwen3.5-122B & $62\rightarrow55$ & $57\rightarrow53$ & $302.0\rightarrow497.7$\\
\bottomrule
\end{tabularx}
\end{table*}

\paragraph{GPT-OSS completion and execution.}
The GPT-OSS completion difference is 50.0 percentage points, with an exploratory paired 95\% interval of $[37.5,62.5]$ points. There are 55 questions completed only by the heterogeneous path and seven only by the homogeneous path (exact McNemar $p<10^{-9}$). Yet raw letter matches change from 81/96 to 83/96: the difference is only 2.1 points, with interval $[-6.3,10.4]$ and $p\approx0.80$. Of the 81 matching homogeneous answers, 57 occur outside successful episodes. The substantial difference in completed-and-matching outcomes thus primarily reflects whether answer-bearing execution reaches a valid terminal state, rather than a demonstrated improvement in underlying answer knowledge. This distinction is essential when evaluating agentic systems, where an intermediate decision can prevent an otherwise reference-matching answer from being returned through the expected completion path.

The execution records provide context for this disparity. First-action multiplicity has a median of 8 in the homogeneous path, whereas the heterogeneous path records one tool in each of its 92 initial actions; four episodes end before an action is recorded. Total recorded LLM calls fall from 4,601 to 901, alongside 922 Jev calls and a change from 476 to 405 agent steps. The intervention consequently alters the organization of computation rather than merely accelerating one fixed operation. A constrained action interface plausibly contributes to completion behavior, particularly given the original multiplicity of GPT-OSS tool calls. However, policy, prompt, and processor changes occur together, so the observed effect should be interpreted as a property of the complete execution configuration.

Latency and cost also favor this integrated configuration. The heterogeneous path is faster in 75/96 question pairs; the median paired time reduction is 132.5 seconds, with interval $[99.6,198.3]$. Among the 21 pairs completed by both paths, medians are 113.4 and 52.6 seconds. That selected subset is informative about shared successes but does not replace the all-attempt result. On 72 complete-cost pairs, aggregate estimated model cost is \$12.6388 versus \$1.8588, a reduction of 85.3\% with interval $[81.8,88.0]$\%. The estimate combines changed invocation counts with different model usage and excludes 24 pairs with incomplete costs.

\paragraph{Contrasting Qwen outcomes.}
For Qwen3-235B, completion declines by 11.5 percentage points, with paired interval $[-19.8,-3.1]$. Completed letter matches decline from 75 to 64 and raw matches from 79 to 67. Median time rises from 114.8 to 136.8 seconds even though the Jev path has a faster first selector in 86/96 pairs. The integrated path records 3,458 LLM calls plus 1,351 Jev calls, compared with 2,626 LLM calls originally. The traces include extended evidence gathering, consistent with a changed trajectory that can outweigh the shorter selector. The records do not identify which changed component causes that trajectory.

Qwen3.5-122B likewise completes fewer questions, 62 versus 55, and its all-attempt median rises from 302.0 to 497.7 seconds. Its completion-difference interval, $[-18.8,+4.2]$ points, includes zero. First selection is faster on the Jev path in 94/96 pairs, but this path introduces 892 Jev calls alongside 1,047 LLM calls, compared with 1,331 original LLM calls. All 40 heterogeneous truncated episodes last at least 600 seconds and end below 12 steps. The timeout is consequently an important feature of the observed outcome distribution, rather than a reason to interpret its median as successful-answer speed.

Both Qwen baselines already produce one initial tool action per question, leaving less observed opportunity to simplify action multiplicity than in GPT-OSS. Further separation can still add calls, state conversion, and decision-induced evidence changes. On 67 complete-cost Qwen3.5 pairs, estimated totals are \$4.531220 and \$4.615546, a 1.9\% increase whose interval spans $[-10.2,+15.9]$\%. Qwen3-235B costs are missing throughout. Together, the Qwen results show that processor differentiation can be operationally feasible while a particular execution boundary reduces integrated value. The relevant systems question is therefore not whether a specialized decision engine is faster in isolation, but whether separating a decision changes the overall distribution of work, state transfers, and terminal outcomes favorably.

\section{Discussion and Systems Implications}
\label{sec:discussion}
The empirical findings suggest three implications for heterogeneous agentic systems: the granularity of operation characterization matters, computational substitution can change the unit of execution, and runtime decisions must account for state-dependent downstream work.

\subsection{Beyond coarse-grained processor affinity}
The BFCL subgroup crossover demonstrates that a broad label such as \emph{bounded decision} can conceal semantically different operations with different processor preferences. A useful operation contract should capture decision conditions and correctness requirements alongside output format. Processor affinity is consequently a conditional, multidimensional quality-latency-resource relationship rather than a fixed ranking of processing engines. BFCL explicitly includes abstention as a benchmark dimension~\cite{patil2025bfcl}. Dyserve studies the adjacent question of how node position and task type affect vulnerability to local errors and verification choices~\cite{qian2026dyserve}; this does not establish the subgroup crossover observed here. Characterizing how these profiles change across contexts is a promising next measurement problem.

\subsection{Execution decomposition changes the comparison}
A single generative invocation may combine action selection and argument generation, whereas a specialized realization separates these into dependent stages. The resulting execution paths can differ in action granularity, context preparation, and subsequent control flow. An important methodological consequence follows: processor assignment and execution policy should be varied independently when a future mechanism study seeks causal attribution. Physical-execution planning and joint model/verifier/backend planning offer related ways to make assignment and execution choices explicit~\cite{wang2026latencyheterogeneous,qian2026dyserve}. Here we characterize integrated realizations; their divergent outcomes reveal why processor-level measurements alone are not sufficient to explain the behavior of a stateful workflow.

\subsection{Toward heterogeneous agentic runtimes}
An operation-aware runtime needs more than a catalogue of models and their isolated inference latencies. It needs operation contracts, quality conditions, conditional affinity profiles, and an account of the coordination costs introduced by decomposition. Since intermediate decisions determine which operations execute next, minimizing local latency need not optimize task completion or end-to-end cost. Related serving systems optimize workflow-level release timing, model routing under congestion, and coordinated implementation choices~\cite{feng2026readiness,ni2026chimera,qian2026dyserve}. Selective execution memory offers a complementary approach to controlling retained routing context~\cite{rajib2026gated}. HCP supplies a foundation for studying such execution policies and measuring their value against homogeneous execution and existing model routing.

The present results examine selected bounded-operation workloads and one integrated agentic application. Additional application domains and controlled experiments isolating decomposition, state transfer, and decision-policy changes will help turn this characterization into predictive runtime mechanisms. The broader systems opportunity is to reason jointly about operation requirements, processor affinity, and execution realization.

\section{Related Work}
\label{sec:related}
\subsection{Agent-serving workload characterization}
Architectural Implications of Agentic AI Workflows connects workflow structure to fragmented CPU/GPU work and studies server mechanisms guided by that characterization~\cite{ref_agentic_architecture}. AgentSysBench examines ten applications across models, tools, and state, showing how serving configuration affects apparent workload bottlenecks~\cite{ref_agentsysbench}. Agentic AI Workload Characteristics studies model re-entry, persistent context, and tool behavior~\cite{ref_agentic_characterization}. Murakkab provides a complementary peer-reviewed systems example of decoupling agentic workflow specification from runtime configuration~\cite{ref_murakkab_2026}. OSWorld-Human studies the end-to-end efficiency of computer-use agents and quantifies trajectory overhead~\cite{ref_osworld_human_2026}. Not All AI Agents Are Equal characterizes task-dependent CPU, disk, memory, and tool-interleaving behavior~\cite{choi2026agentsunequal}. These studies establish broader stack heterogeneity; HCP focuses on computational differences within the cognitive work often grouped under model inference. Peer-reviewed inference characterization such as ServeGen and fine-grained profiling through ProfInfer further show why workload structure and measured execution behavior are prerequisites for systems optimization~\cite{ref_servegen_2026,ref_profinfer_2026}. The levels are complementary: semantic decomposition can add a processor boundary that changes the resource and communication behavior measured by serving studies.

Semantics, Workflows, and Infrastructure connects task initiation, workflow relationships, and inference demand in production traces~\cite{ref_production_semantics}. Its distinction between logical task boundaries and context-based serving affinity is especially relevant to HCP's state-transfer concerns. The distinction matters when splitting a mixed model invocation creates a new boundary that the original task graph did not expose. HCP examines that finer unit through bounded operation contracts and a static decomposition in one application. It links semantic requirements to a processor interface, while the production study explains how broader task and context relationships shape infrastructure demand.

\subsection{Model routing and cascades}
RouteLLM learns request-level model selection from preference data, while FrugalGPT uses cascades to trade cost against response quality~\cite{ref_routellm,ref_frugalgpt}. AgentRouter is a closer comparison: it assigns individual trajectory steps using task, format, and context features and explicitly accounts for dependencies~\cite{ref_agentrouter_2026}. It therefore already addresses within-workflow diversity; HCP instead characterizes the computational requirements and execution boundaries underlying those steps. Our focus is the computational meaning and cost of a step boundary, including a mixed call that must be split to expose a bounded operation. Chimera couples semantic model routing with workflow-length and congestion predictions~\cite{ni2026chimera}. Gated-Memory Routing conditions role and backbone choices on compact learned execution memory~\cite{rajib2026gated}. DeOrch separates worker-agnostic planning from worker selection using matchability feedback~\cite{wu2026deorch}. These approaches already address dependencies, state, or worker suitability. HCP focuses more specifically on cognitive computational requirements, compatible processing mechanisms, and the effects of introducing semantic execution boundaries.

\subsection{Compound systems and specialized decision processing}
Compound AI systems compose models and other components; LLMSelector studies per-module model assignment and its effect on end-to-end quality~\cite{ref_compound}. HCP similarly separates operations from implementations, but examines when compatibility, semantic transfer, and differing execution mechanisms make that composition a heterogeneous-processing problem. This operation-level characterization complements module-level optimization. Mixture-of-experts dispatch within a model likewise operates at a different boundary from application-level contracts and semantic state transfer.

Specialized decision interfaces provide concrete candidate processors. Jev exposes bounded decisions; REFLEX with Jev studies selective agent control, and S1-MAS examines decision-guided computational division of labor~\cite{ref_jev,ref_reflex,ref_s1mas}. These precedents overlap directly with the decomposition used here. We treat static specialist integration as an empirical instance of HCP and compare positive and negative cases, while emphasizing a workload-first understanding of processor affinity and workflow realization. Dyserve further co-plans models, verification policies, and backends, recognizing that stage-specific correctness and execution costs interact~\cite{qian2026dyserve}. The same-state D1 measurements add a separate quality-latency characterization under matched bounded contracts.

\subsection{Heterogeneous runtime planning and workflow scheduling}
Classical task runtimes such as StarPU and PaRSEC manage task placement, dependencies, and data movement across heterogeneous resources~\cite{augonnet2011starpu,bosilca2013parsec}. Recent agent-serving work brings complementary forms of heterogeneity into LLM workflows. Chimera combines semantic model routing with workflow-level latency and congestion estimates~\cite{ni2026chimera}. Latency-aware orchestration constructs physical execution alternatives for heterogeneous GPU pools~\cite{wang2026latencyheterogeneous}, while tail-aware scheduling distinguishes workflow readiness from release into inference serving~\cite{feng2026readiness}. Dyserve jointly selects model, verification, and backend plans under serving-load variation~\cite{qian2026dyserve}. These systems optimize execution realization, assignment, and resource management. HCP's emphasis is a workload-first description of cognitive-operation contracts, conditional processor compatibility, and the consequences of introducing semantic boundaries between different processing mechanisms. The approaches are complementary: HCP does not claim to introduce task--processor separation or dependency-aware assignment, but characterizes cognitive processing at both operation and workflow levels, including divergent and negative outcomes.

\section{Conclusion}
\label{sec:conclusion}
This paper introduced Heterogeneous Cognitive Processing (HCP), a workload-first systems abstraction for understanding computational diversity in agentic workflows. Rather than defining heterogeneity through a collection of models, HCP separates cognitive-operation requirements, conditional processor affinity, and realized execution. Our empirical characterization reveals different quality-latency profiles across deployed processors, including variation within bounded decision tasks, and contrasting outcomes when specialized processing is integrated into complete agentic workflows.

These findings highlight the distinction between local computational specialization and its realized systems value. Processor affinity, operation decomposition, semantic dependencies, and decision-dependent trajectories jointly influence agentic execution. HCP provides a foundation for operation-aware profiling and future execution mechanisms that account for quality requirements, coordination overhead, and workflow-level objectives.

\FloatBarrier
\bibliographystyle{IEEEtran}
{\small\raggedright\bibliography{references}}

\end{document}